\documentclass[11pt]{article}
\usepackage[T1]{fontenc}
\usepackage{lmodern}
\usepackage[letterpaper,margin=1.1in]{geometry}
\usepackage{amsmath,amssymb,amsthm,mathtools}
\usepackage{microtype}
\usepackage[hidelinks]{hyperref}
\hypersetup{pdftitle={Explicit Asymptotically Good Linear Tree Codes with Efficient Decoding},pdfauthor={Haoran Wang}}
\numberwithin{equation}{section}
\newtheorem{theorem}{Theorem}[section]
\newtheorem{lemma}[theorem]{Lemma}
\newtheorem{corollary}[theorem]{Corollary}
\newtheorem{claim}[theorem]{Claim}
\theoremstyle{remark}
\newtheorem*{remark}{Remark}
\newcommand{\F}{\mathbb F}
\newcommand{\N}{\mathbb N}
\newcommand{\dist}{\operatorname{dist}}
\newcommand{\softO}{\widetilde O}
\newcommand{\supp}{\operatorname{supp}}
\allowdisplaybreaks[2]
\title{Explicit Asymptotically Good Linear Tree Codes with Efficient Decoding}
\author{Haoran Wang\\\texttt{whr.hrwang@gmail.com}}
\date{}
\begin{document}
\maketitle
\begin{abstract}
We construct an explicit binary-input linear tree code of constant rate and constant relative distance for streams of unbounded length. A deterministic decoder recovers the first $t$ input bits whenever the fraction of corrupted symbols in each suffix of the received prefix is at most a fixed positive constant. Encoding and decoding a prefix of length $t$ both take $\widetilde O(t)$ bit operations, including the construction of the auxiliary codes. The main ingredient is a polynomial-valued code in which dyadic shifts of Cauchy coefficients allow errors on successive intervals to be recovered by rational interpolation. An ordering of the coefficient recovery tasks resolves the dependencies between these intervals. Two rounds of alphabet reduction preserve the decoding guarantee and give a code over a fixed binary vector alphabet.
\end{abstract}

\section{Introduction}
A tree code encodes a stream online, with the $i$-th output symbol depending only on the first $i$ input symbols. Its relative distance is at least $\delta$ if the encodings of any two inputs first differing at position $u$ differ in at least a $\delta$ fraction of the positions in $[u,t]$ for every $t\ge u$. This distance requirement applies to every divergence position and every subsequent prefix, even if the two input streams agree again after their first difference. For a binary input and an output alphabet $\Sigma$, the rate is $1/\log_2 |\Sigma|$.

Schulman introduced tree codes to protect interactive protocols against adversarial noise and proved the existence of binary-input tree codes with constant rate and constant relative distance \cite{Sch93,Sch96}. Finding explicit constructions with both parameters bounded away from zero has been a central problem in interactive coding. Cohen, Haeupler, and Schulman \cite{CHS18} obtained explicit codes of constant distance with rate $\Omega(1/\log\log n)$ at depth $n$. Subsequent work achieved constant rate at the expense of a distance that decreases with the depth \cite{BCY22,Yan26}.

Efficient decoding poses a further problem. A bound on the total number of corrupted symbols in a prefix alone cannot guarantee recovery of its most recent input bits: by causality, changing the last input bit can affect only the last output symbol. We therefore consider a suffix-wise error bound, which restricts the fraction of corrupted symbols in every suffix of the received prefix.

Our approach is to construct a code together with its decoder. The construction combines a hierarchy of dyadic shifts with Cauchy matrices, so that the equations governing the errors can be separated into a sequence of rational interpolation problems. The decoding guarantee in turn yields the required tree-code distance.

\subsection{Main results}
We obtain a uniform, $\F_2$-linear construction with constant rate and distance, and deterministic near-linear-time algorithms for encoding and decoding.

\begin{theorem}\label{thm:main}
Let $a=528$ and $\varepsilon=1/6144$. There is a causal $\F_2$-linear map $C:\F_2^{\N}\to(\F_2^a)^{\N}$ with tree-code distance at least $\varepsilon$. A single deterministic decoder, for every $t\ge1$ and every input stream $x$, given $r\in(\F_2^a)^t$ satisfying
\begin{equation}\label{eq:suffix}
 \dist(r_{u:t},C(x)_{u:t})\le\varepsilon(t-u+1)\qquad(1\le u\le t),
\end{equation}
outputs $x_{1:t}$. A deterministic encoder computes $C(x)_{1:t}$ from $x_{1:t}$. Both algorithms are uniform in $t$ and use $\softO(t)$ bit operations, including the construction of all auxiliary codes.
\end{theorem}

Here $\dist$ denotes Hamming distance over $\F_2^a$: a corrupted output symbol counts as one error, regardless of the number of altered bits in that symbol. The code has rate $1/a$ and does not depend on a prescribed stream length. The running times are for encoding or decoding an entire prefix of length $t$. In particular, the decoder recovers the prefix from the received symbols without access to any previously decoded input.

\subsection{Proof overview}
We start from a code over large symbols. Let $N=2^k$ and let $\F$ be a field with $2N$ elements. An input symbol is a polynomial $x_j(Z)\in\F[Z]$ of degree at most $k$, and the $i$-th output is $(x_i,y_i)$ with
\[
 y_i(Z)=\sum_{j\le i}\frac{Z^{k-\ell(i,j)}}{\alpha_i-\beta_j}\,x_j(Z).
\]
Here $\alpha_1,\dots,\alpha_N,\beta_1,\dots,\beta_N$ are distinct elements of $\F$, and $\ell(i,j)$ is the level of the smallest dyadic interval containing both $i$ and $j$. The resulting lower triangular matrix has a useful block structure: whenever a dyadic interval $I$ lies strictly after a disjoint dyadic interval $J$, its block on rows $I$ and columns $J$ is a Cauchy matrix multiplied by a single monomial.

The systematic component gives a tentative input word. Subtracting its predicted check symbols from the received check symbols leaves equations in the input errors and the errors in the check symbols. We partition the received prefix $[1,t]$ into consecutive dyadic intervals $J_1,\dots,J_m$ whose remaining suffix lengths decrease geometrically. Each nonfinal interval $J_l$ has a successor $J_{l+1}$ long enough to provide the observations needed to recover its errors. The suffix condition bounds the total number of corrupted symbols across these two intervals.

The equations for $J_l$, however, also involve errors from earlier intervals and from $J_{l+1}$ itself. We exploit the shifts to recover one polynomial coefficient at a time. The shift between two disjoint dyadic intervals is constant, whereas the shifts within a dyadic interval are larger. The decoder assigns each interval an offset depending on the changes in the levels of successive intervals, and orders the recovery tasks by the sum of the coefficient index and this offset. In this order, every interfering coefficient has already been recovered when it is needed. Subtracting these contributions leaves observations of the form $\sum_{j\in J_l}c_j/(\alpha_i-\beta_j)$ plus noise.

The remaining observations are evaluations of a rational function with unknown poles among the prescribed points $\beta_j$. Its numerator and denominator have degrees controlled by the number of nonzero coefficients $c_j$. An error-locator polynomial absorbs the corrupted evaluations, and the extended Euclidean algorithm recovers the rational function and hence its residues. The same dyadic block structure permits fast computation of the residuals after each recovery task. Since the suffix lengths decrease geometrically, the total size of the interpolation and residual-update problems is nearly linear in the length of the prefix, up to the polynomial coefficient length and logarithmic factors.

The large-alphabet code has rate at least $1/3$ and uses $O(\log^2n)$ bits per symbol. We reduce the alphabet in two rounds using overlapping windows as in \cite{BCY22,CHS18}. The output for each completed input block is protected by a block code and transmitted during the next block, while overlapping local tree codes protect the most recent inputs. The first round reduces the required local depth to $O(\log^2 n)$ and the second to $O((\log\log n)^2)$. At that depth, exhaustive search for a constant-alphabet linear tree code takes $n^{o(1)}$ time. A geometric transmission schedule then extends the finite-depth codes to a single code for streams of unbounded length. At any time $t$, it provides the decoder with the first $t$ symbols of a finite-depth code whose depth is at most $2t$. Each virtual symbol is transmitted no earlier than its own index, and each physical symbol contains at most two of the virtual symbols of the selected code. These properties ensure that the suffix-wise error bound survives the change of time indices, with only a constant loss in the decoding radius.

Section~\ref{sec:base} develops the polynomial-valued code and its decoder. Section~\ref{sec:reduce} gives the alphabet reduction and the extension to unbounded depth. The auxiliary constructions and the running-time analysis of the polynomial-valued code are given in the appendices.

\subsection{Related work}
Evans, Klugerman, and Schulman constructed tree codes over polynomial-size alphabets \cite{EKS94}. Braverman \cite{Bra12} gave a deterministic subexponential-time construction over a constant-size alphabet. Gelles, Haeupler, Kol, Ron-Zewi, and Wigderson \cite{GHKRW16} constructed systematic linear tree codes with constant rate, distance $\Omega(1/\log n)$, and $O(\log n)$ bits per symbol, with polynomial-time encoding and decoding. At constant rate, the distance bounds of Ben Yaacov, Cohen, and Yankovitz \cite{BCY22} and Yankovitz \cite{Yan26} are $\Omega(1/(\log\log n)^2)$ and $\Omega(1/\log\log n)$, respectively; the latter construction uses MDS tree codes. Linear and MDS tree codes are closely connected to triangular totally nonsingular matrices \cite{Pud16,Pud22,BH20}. Other candidate constructions use conjectures about exponential sums and Pascal determinants \cite{MS14,BCN21}.

Narayanan and Weidner \cite{NW20} gave a randomized polynomial-time decoder for the CHS code. Yankovitz \cite{Yan25} obtained a linear variant of the CHS construction using shifts of binary vectors. Cohen, Schulman, and Srivastava \cite{CSS26} proved a tradeoff between the rate of a tree code and an additional recovery property, called immediacy, defined on hierarchical partitions. For a survey of interactive coding, see \cite{Gel17}.

\paragraph{Concurrent work.} Independently and concurrently, Dittmer and Ostrovsky \cite{DO26} give an explicit infinite tree code of constant rate and constant relative distance. The two large-alphabet constructions share the use of reciprocal coefficients and shifts determined by the common binary prefix of the indices. The analyses take different approaches. Dittmer and Ostrovsky work over a prime field and establish distance directly by bounding the zeros of reciprocal sums on suitable intervals. They also analyze successive online encoding, including its worst-case cost per input bit. Our construction uses fields of characteristic two to obtain a binary linear code. We use rational interpolation and an ordering of coefficient recovery tasks to give a deterministic near-linear-time prefix decoder, from which we derive the distance bound.

\section{Preliminaries}
Write $[n]=\{1,\dots,n\}$ and $x_{u:t}=(x_u,\dots,x_t)$. Logarithms without a specified base are to base $2$. The notation $\softO$ suppresses polylogarithmic factors. We measure running time in bit operations on a word RAM with $O(\log(n+1))$-bit words. A code $C:\Sigma_{\rm in}^n\to\Sigma_{\rm out}^n$ is causal if $C(x)_i$ depends only on $x_{1:i}$. For a prefix $z\in\Sigma_{\rm in}^t$, we write $C(z)_{1:t}$ for its uniquely determined encoded prefix. For $\delta>0$, it has tree-code distance at least $\delta$ if for all $x,x'$ with $x_u\ne x'_u$ and $x_{1:u-1}=x'_{1:u-1}$, and all $t\ge u$,
\[
 \dist(C(x)_{u:t},C(x')_{u:t})\ge\delta(t-u+1).
\]
For infinite streams this is required for every finite prefix. A decoder of radius $\varepsilon$ for $C$ is an algorithm that, for every $t$, returns $x_{1:t}$ from every $r\in\Sigma_{\rm out}^t$ that satisfies \eqref{eq:suffix}.

\begin{lemma}\label{lem:dist}
If a causal code has a decoder of radius $\varepsilon$, then its tree-code distance is at least $\varepsilon$.
\end{lemma}
\begin{proof}
Let $x,x'$ first differ at $u$, and suppose $\dist(C(x)_{u:t},C(x')_{u:t})\le\varepsilon(t-u+1)$ for some $t\ge u$. Let $d(j)=\dist(C(x)_{1:j},C(x')_{1:j})$ for $0\le j\le t$. By causality $d(u-1)=0$, and the assumption reads $d(t)-\varepsilon t\le d(u-1)-\varepsilon(u-1)$. Let $v$ be the largest minimizer of $f(j)=d(j)-\varepsilon j$ over $0\le j\le t$. On $[0,u-1]$ we have $f(j)=-\varepsilon j$, which is strictly decreasing. Together with $f(t)\le f(u-1)$ this gives $v\ge u$. For every $w\in[v]$, minimality of $v$ gives $f(v)\le f(w-1)$, that is,
\[
 \dist(C(x)_{w:v},C(x')_{w:v})\le\varepsilon(v-w+1).
\]
So $r=C(x)_{1:v}$ satisfies \eqref{eq:suffix} with $t=v$ both for the input $x$ and for the input $x'$. The decoder returns the same word on both, but $x_{1:v}\ne x'_{1:v}$ because $v\ge u$. This is a contradiction.
\end{proof}

For polynomials of degree at most $d$ over a field $\F$, fast multiplication and division with remainder take $\softO(d)$ operations in $\F$ \cite[Chs.~8--9]{GG13}. Multipoint evaluation and interpolation at $O(d)$ points have the same complexity \cite[Ch.~10]{GG13}, as do gcd and the extended Euclidean algorithm stopped at a prescribed remainder degree \cite[Ch.~11]{GG13}. Over $\F_{2^m}$ with $m=O(\log n)$ an operation in $\F$ costs $\mathrm{poly}(m)$ bit operations.

\section{A polynomial-valued code with efficient decoding}\label{sec:base}
\subsection{The code}
Let $N=2^k$ with $k\ge0$, and let $\F=\F_{2N}$. Fix distinct elements $\alpha_1,\dots,\alpha_N,\beta_1,\dots,\beta_N\in\F$. A dyadic interval of level $h$ is a set $((v-1)2^h,v2^h]\cap\N$ with $v\ge1$. For $i,j\in[N]$ let
\[
 \ell(i,j)=\min\{h\ge0:\lceil i/2^h\rceil=\lceil j/2^h\rceil\}
\]
be the level of the smallest dyadic interval containing $i$ and $j$. If $I\ne J$ are disjoint dyadic intervals then $\ell(i,j)$ takes the same value for all $i\in I$, $j\in J$, namely the level of the smallest dyadic interval containing $I\cup J$. We denote it by $\ell(I,J)$.

The input symbols are polynomials $x_j\in\F[Z]$ of degree at most $k$, and the code is
\begin{equation}\label{eq:code}
 C_N(x)_i=(x_i,y_i),\qquad y_i(Z)=\sum_{j=1}^{i}\frac{Z^{k-\ell(i,j)}}{\alpha_i-\beta_j}\,x_j(Z)\qquad(i\in[N]).
\end{equation}
The degree of $y_i$ is at most $2k$. With a fixed binary representation of $\F$, an input symbol has $(k+1)^2$ bits, and an output symbol has $(3k+2)(k+1)\le3(k+1)^2$ bits. We use the coefficient representation, padded with zeros to $3(k+1)^2$ bits when a fixed-length block interface is needed. The code is causal and $\F_2$-linear, with rate at least $1/3$. For a depth $n$ that is not a power of two we use the first $n$ symbols of $C_N$ with $N=2^{\lceil\log n\rceil}$.

\begin{theorem}\label{thm:base}
Let $1\le t\le N$. There is a deterministic algorithm that recovers $x_{1:t}$ from every received prefix $(\tilde x_i,\tilde y_i)_{i\le t}$ in which every suffix $[u,t]$ contains at most $(t-u+1)/12$ symbols with $(\tilde x_i,\tilde y_i)\ne(x_i,y_i)$. Given the field and the points $\alpha_i,\beta_j$, encoding and decoding take $\softO(t(k+1))$ operations in $\F$.
\end{theorem}

The decoder uses the systematic symbols as tentative values and treats their discrepancies from the true input as unknown sparse errors. We first give the algebraic recovery procedure for a single Cauchy block, then show how the dyadic shifts allow it to be applied repeatedly. The running-time analysis is in Appendix~\ref{app:time}.

\subsection{Decoding Cauchy sums with errors}
The following lemma recovers sparse coefficients from noisy evaluations of a Cauchy sum. Both the unknown coefficients and the observation errors enter a single support budget. This is useful for tree codes because the two types of errors arise on disjoint sets of time positions.

\begin{lemma}\label{lem:cauchy}
Let $\beta_1,\dots,\beta_g,\alpha_1,\dots,\alpha_h$ be pairwise distinct elements of a field $\F$ of characteristic $2$, and let $U$ be an integer with $2U\le h$. Let $c\in\F^g$ and $\xi\in\F^h$ satisfy $|\supp c|+|\supp\xi|\le U$, and put
\[
 w_i=\sum_{j=1}^{g}\frac{c_j}{\alpha_i-\beta_j}+\xi_i\qquad(i\in[h]).
\]
Then $c$ is determined by $w$. If $\F=\F_{2^m}$, it can be computed from $w$ in $\softO(g+h)$ operations in $\F$.
\end{lemma}
\begin{proof}
If $U=0$ then $c=0$ and $\xi=0$, so the decoder returns $0$. Assume $U\ge1$ and write $F(z)=\sum_jc_j/(z-\beta_j)$. Let $S=\supp c$, $s=|S|$, and
\[
 Q(z)=\prod_{j\in S}(z-\beta_j),\qquad P(z)=\sum_{j\in S}c_j\prod_{j'\in S\setminus\{j\}}(z-\beta_{j'}),
\]
so that $F=P/Q$, $\deg Q=s$, and $\deg P<s$. Since $P(\beta_j)=c_jQ'(\beta_j)\ne0$ for $j\in S$, the polynomials $P$ and $Q$ are coprime, and $c_j=P(\beta_j)/Q'(\beta_j)$ for $j\in S$.

Consider the first $2U$ observations, and let $T\subseteq[2U]$ be the set of $i$ with $\xi_i\ne0$, so $s+|T|\le U$. Put $L(z)=\prod_{i\in T}(z-\alpha_i)$. Then $A_0=PL$ and $B_0=QL$ satisfy
\begin{equation}\label{eq:keyeq}
 A(\alpha_i)=w_iB(\alpha_i)\quad(i\in[2U]),\qquad \deg A<U,\quad\deg B\le U,
\end{equation}
because $w_i=P(\alpha_i)/Q(\alpha_i)$ for $i\notin T$, and both sides vanish for $i\in T$. Now let $(A,B)$ be any solution of \eqref{eq:keyeq} with $B\ne0$. For $i\in[2U]\setminus T$,
\[
 (AQ-PB)(\alpha_i)=B(\alpha_i)\bigl(w_iQ(\alpha_i)-P(\alpha_i)\bigr)=0,
\]
while $\deg(AQ-PB)\le U+s-1$ and $2U-|T|\ge U+s$. Hence $AQ=PB$, that is, $A/B=P/Q$. The poles of the reduced rational function are exactly the points $\beta_j$ with $j\in\supp c$, and the corresponding coefficients are its residues. Thus every nonzero-denominator solution of \eqref{eq:keyeq} determines the same $c$.

For the algorithm, let $M=\prod_{i\le2U}(z-\alpha_i)$ and let $W$ be the polynomial of degree less than $2U$ with $W(\alpha_i)=w_i$. Then \eqref{eq:keyeq} is equivalent to $A\equiv WB\pmod M$. Use the convention $\deg 0=-\infty$. Run the extended Euclidean algorithm on $(M,W)$, with remainders $r_i\equiv v_iW\pmod M$ and $v_{-1}=0$, $v_0=1$, and stop at the first $r_i$ with $\deg r_i<U$. If $i=0$ then $v_0=1$. Otherwise $\deg r_{i-1}\ge U$. Write $r_{-1}=M$, $r_0=W$, and let $q_i$ be the quotient in the division of $r_{i-2}$ by $r_{i-1}$. The recursions are
\[
 r_i=r_{i-2}-q_i r_{i-1},\qquad v_i=v_{i-2}-q_i v_{i-1}.
\]
For $i=1$ we have $v_1=-q_1$ and $\deg v_1=\deg M-\deg r_0$. Inductively, $\deg v_{i-2}<\deg v_{i-1}$ and $\deg q_i=\deg r_{i-2}-\deg r_{i-1}>0$. Thus
\[
 \deg v_i=\deg q_i+\deg v_{i-1}=\deg M-\deg r_{i-1}\le U.
\]
This also applies if $r_i=0$, and $v_i\ne0$. So $(A,B)=(r_i,v_i)$ solves \eqref{eq:keyeq}. Divide both by $\gcd(A,B)$ to obtain $(P,Q)$ up to a common scalar. Then $c_j=P(\beta_j)/Q'(\beta_j)$ if $Q(\beta_j)=0$ and $c_j=0$ otherwise; this is invariant under the scalar. Interpolation, the stopped Euclidean algorithm, the gcd, and the evaluations at $\beta_1,\dots,\beta_g$ take $\softO(U+g)$ operations by \cite[Chs.~10--11]{GG13}. The reconstruction uses the Euclidean key-equation method of \cite{SKHN75}. Equivalently, the observations are the syndrome of $(c,\xi)$ for a code with systematic parity-check matrix $\bigl((1/(\alpha_i-\beta_j))_{i,j}\mid I_h\bigr)$, the Cauchy form of generalized Reed--Solomon codes \cite{RL89}.
\end{proof}

\subsection{Dyadic partition of a prefix}\label{sec:partition}
The partition below balances the need for enough observations after each interval against the suffix error budget. In particular, the next interval has length at least a fixed fraction of the suffix beginning at the current interval.

Fix $t\le N$. Put $R_1=t$ and define consecutive intervals $J_1,J_2,\dots$ by
\[
 |J_l|=h_l=\max\{2^s:2^{s+1}\le R_l\}\ (R_l\ge2),\qquad R_{l+1}=R_l-h_l,
\]
and let the last interval $J_m$ be the singleton $\{t\}$, where $R_m=1$. So $R_l=t-\min J_l+1$.

\begin{lemma}\label{lem:part}
Every $J_l$ is dyadic, and for all $l<m$,
\[
 2h_l\le R_l<4h_l,\qquad |J_{l+1}|\ge R_l/6,\qquad R_{l+1}\le\tfrac34R_l.
\]
In particular $\sum_{l=1}^mR_l\le4t$ and $m\le1+\log_{4/3}t$.
\end{lemma}
\begin{proof}
The first inequality is the definition of $h_l$, and it gives $R_{l+1}=R_l-h_l\le\frac34R_l$. Next, $R_{l+1}\in[h_l,3h_l)$. If $h_l\ge2$, then $R_{l+1}\ge2$ and the next size is
\[
 h_{l+1}=\begin{cases}h_l/2,&2h_l\le R_l<3h_l,\\ h_l,&3h_l\le R_l<4h_l,\end{cases}
\]
because $R_{l+1}/2$ lies in $[h_l/2,h_l)$ in the first case and in $[h_l,3h_l/2)$ in the second. Thus $h_{l+1}>R_l/6$ in the first case, and $h_{l+1}>R_l/4$ in the second. If $h_l=1$, then $R_l\in\{2,3\}$ and $|J_{l+1}|=1\ge R_l/6$. The sizes $h_l$ are non-increasing powers of two, so the start $1+\sum_{q<l}h_q$ of $J_l$ minus one is a multiple of $h_l$, and $J_l$ is dyadic. Finally $R_l\le(3/4)^{l-1}t$ gives $\sum_lR_l\le4t$, and $R_m=1$ gives the bound on $m$.
\end{proof}

For $l<m$ put $H_l=\ell(J_l,J_{l+1})$ and $g_l=\log|J_l|$.

\begin{lemma}\label{lem:levels}
(a) For $1\le a<b\le m$, $\ \ell(J_a,J_b)=\max_{a\le l<b}H_l$. \quad (b) For $l+1<m$, $\ H_l\ge g_{l+1}+1$ and $H_{l+1}\ge g_{l+1}+1$.
\end{lemma}
\begin{proof}
(a) Let $D$ be the smallest dyadic interval containing $J_a\cup J_b$, of level $L=\ell(J_a,J_b)$, with halves $D'$ and $D''$. Then $J_a\subseteq D'$ and $J_b\subseteq D''$. Each $J_l$ with $a\le l\le b$ lies in $D$, and it is dyadic and different from $D$, so it lies in $D'$ or in $D''$. As the intervals are consecutive, there is $c\in[a,b)$ with $J_c\subseteq D'$ and $J_{c+1}\subseteq D''$, and $H_c=L$. For every $l\in[a,b)$, $J_l\cup J_{l+1}\subseteq D$ gives $H_l\le L$.

(b) The smallest dyadic interval containing $J_l\cup J_{l+1}$ contains $J_{l+1}$, which has level $g_{l+1}$, and it is different from $J_{l+1}$ because it also contains the disjoint interval $J_l$. So $H_l>g_{l+1}$. The same argument applies to $J_{l+1}\cup J_{l+2}$.
\end{proof}

\subsection{Proof of Theorem~\ref{thm:base}}
Fix the received prefix, and let $E$ be the set of $i\le t$ with $(\tilde x_i,\tilde y_i)\ne(x_i,y_i)$. Put
\[
 e_j=x_j-\tilde x_j,\qquad \xi_i=\tilde y_i-y_i,\qquad e_{j,\nu}=[Z^\nu]e_j\ \ (\text{set to }0\text{ for }\nu\notin[0,k]).
\]
Since $\F$ has characteristic two, the residuals computed by the decoder satisfy
\[
 \rho_i=\tilde y_i-\sum_{j\le i}\frac{Z^{k-\ell(i,j)}}{\alpha_i-\beta_j}\tilde x_j=\xi_i+\sum_{j\le i}\frac{Z^{k-\ell(i,j)}}{\alpha_i-\beta_j}e_j .
\]
Moreover $e_j=0$ and $\xi_j=0$ for $j\notin E$. The suffix $\{t\}$ has at most $1/12<1$ errors, so $t\notin E$, and $e_t=\xi_t=0$. Let $J_1,\dots,J_m$ be the partition of Section~\ref{sec:partition}. If $m=1$ then $t=1$, and the decoder returns $\tilde x_t$. Otherwise define, for $1\le l\le m-1$,
\[
 p_l=\sum_{q=1}^{l-1}(H_q-H_{q+1})_+ ,\qquad (r)_+=\max(r,0),
\]
where the sum is empty for $l=1$. For $1\le l\le m-1$ and $0\le\nu\le k$, the task $(\nu,l)$ is to find $e_{j,\nu}$ for all $j\in J_l$. The decoder performs the tasks in increasing lexicographic order of $(\nu+p_l,\,l)$. The offsets compensate for decreases in the levels $H_l$, which can cause an earlier interval to contribute a higher-degree coefficient to the same observation. Ordering by coefficient degree alone would not account for these changes. After each task the decoder subtracts the recovered terms from the residuals:
\[
 \rho_i\leftarrow\rho_i-\sum_{j\in J_l,\ j\le i}\frac{e_{j,\nu}Z^{\nu+k-\ell(i,j)}}{\alpha_i-\beta_j}\qquad(i\ge\min J_l).
\]
The decoder returns the received systematic symbols plus the recovered error polynomials for $j<t$, together with $\tilde x_t$. We prove by induction that each task succeeds and that the residuals $\rho_i$ contain only $\xi_i$ and the contributions of the coefficients not yet recovered.

\medskip
\noindent\textbf{The observations of a task.} Fix a task $(\nu,l)$, assume that all preceding tasks have succeeded, and put $d=\nu+k-H_l$. For $i\in J_{l+1}$, let $\rho_i^0$ denote the initial residual. Grouping its terms by interval and taking the coefficient of $Z^d$ gives
\begin{align}
 [Z^d]\rho_i^{0}={}&\sum_{a<l}\ \sum_{j\in J_a}\frac{e_{j,\nu+\ell(J_a,J_{l+1})-H_l}}{\alpha_i-\beta_j}
 +\sum_{j\in J_l}\frac{e_{j,\nu}}{\alpha_i-\beta_j}\notag\\
 &+\sum_{\substack{j\in J_{l+1}\\ j\le i}}\frac{e_{j,\nu+\ell(i,j)-H_l}}{\alpha_i-\beta_j}+[Z^d]\xi_i. \label{eq:obs}
\end{align}
The middle sum is the Cauchy sum we wish to recover. The first sum involves earlier intervals, and the third involves errors internal to the observation interval. Although these terms need not have lower degree than the desired coefficient, the adjusted order places all their nonzero coefficients before the current task.

\begin{claim}\label{cl:order}
(a) Let $a<l$ and $\mu=\nu+\ell(J_a,J_{l+1})-H_l$. Then $\mu+p_a\le\nu+p_l$. (b) Let $l+1<m$, $j\le i$ in $J_{l+1}$ and $\mu=\nu+\ell(i,j)-H_l$. Then $\mu+p_{l+1}\le\nu+p_l-1$. (c) If $l+1=m$, the third sum in \eqref{eq:obs} is zero.
\end{claim}
\begin{proof}
(a) By Lemma~\ref{lem:levels}(a), $\ell(J_a,J_{l+1})=\max_{a\le q\le l}H_q=H_b$ for some $b\in[a,l]$. Therefore
\[
 p_l-p_a=\sum_{q=a}^{l-1}(H_q-H_{q+1})_+\ \ge\ \sum_{q=b}^{l-1}(H_q-H_{q+1})=H_b-H_l=\mu-\nu,
\]
as $(r)_+\ge r$ and $(r)_+\ge0$. This is (a).

(b) We have $p_{l+1}-p_l=(H_l-H_{l+1})_+=H_l-\min(H_l,H_{l+1})$ and $\ell(i,j)\le g_{l+1}$. Hence
\[
 \mu+p_{l+1}-\nu-p_l\le g_{l+1}-\min(H_l,H_{l+1})\le-1
\]
by Lemma~\ref{lem:levels}(b).

(c) Here $J_{l+1}=\{t\}$, and $e_t=0$.
\end{proof}

If $\mu\notin\{0,\dots,k\}$, the corresponding coefficient is zero. Otherwise, in case (a) the pair $(\mu+p_a,a)$ precedes $(\nu+p_l,l)$ lexicographically because $a<l$, and in case (b) the task $(\mu,l+1)$ has a strictly smaller first coordinate. The induction hypothesis therefore removes all the contributions in the first and third sums of \eqref{eq:obs}. The current residuals satisfy, for $i\in J_{l+1}$,
\begin{equation}\label{eq:obs2}
 w_i:=[Z^d]\rho_i=\sum_{j\in J_l}\frac{e_{j,\nu}}{\alpha_i-\beta_j}+[Z^d]\xi_i .
\end{equation}

\medskip
\noindent\textbf{Solving a task.} Let $s$ be the number of $j\in J_l$ with $e_{j,\nu}\ne0$, and $e$ the number of $i\in J_{l+1}$ with $[Z^d]\xi_i\ne0$. Both are bounded by the number of corrupted symbols in the respective interval. The intervals are disjoint and contained in $[\min J_l,t]$, which is a suffix of length $R_l$. Hence $s+e\le|E\cap[\min J_l,t]|\le R_l/12$. Put $U=\lfloor R_l/12\rfloor$. By Lemma~\ref{lem:part}, $2U\le R_l/6\le|J_{l+1}|$. Lemma~\ref{lem:cauchy}, applied with $\alpha_i$ for $i\in J_{l+1}$ and $\beta_j$ for $j\in J_l$, recovers $(e_{j,\nu})_{j\in J_l}$ from $(w_i)_{i\in J_{l+1}}$. The invariant holds initially, and the update removes precisely the contributions just recovered. Thus every task succeeds, all $e_j$ for $j<t$ are recovered, and $x_t=\tilde x_t$. \qed

\begin{remark}
For $t=13$ the partition has lengths $(4,4,2,1,1,1)$, levels $(H_l)=(3,4,2,1,3)$, and offsets $(p_l)=(0,0,2,3,3)$. For the task $(\nu,3)$ the coefficients of $J_1$ and $J_2$ that enter the observations have index $\nu+2$ and offset $0$, so their priority equals $\nu+2=\nu+p_3$, with a smaller interval index. The coefficients of $J_4=\{11\}$ have index $\nu-2$ and priority $\nu+1$.
\end{remark}

\section{Constant alphabet and unbounded depth}\label{sec:reduce}
\subsection{Ingredients}
The alphabet reduction uses two auxiliary codes. The first is a concatenated block code, constructed in Appendix~\ref{app:block}.

\begin{lemma}\label{lem:block}
For every integer $B\ge1$, there is a binary linear block code
\[
 E_B:\F_2^{3B}\longrightarrow(\F_2^{48})^B
\]
with a deterministic decoder correcting at most $B/128$ corrupted symbols. The code can be constructed in time $2^{O(\log^2(B+1))}$ and encoded and decoded in time polynomial in $B$ after construction.
\end{lemma}

The second is a short linear tree code obtained by exhaustive search (Appendix~\ref{app:small}).

\begin{lemma}\label{lem:small}
For every $d\ge1$ there is a causal $\F_2$-linear code $C:\F_2^d\to(\F_2^8)^d$ with a decoder of radius $1/8$. The code and the decoder can be constructed in time $2^{O(d)}$. After that, encoding takes $\mathrm{poly}(d)$ time and decoding takes $2^{O(d)}$ time.
\end{lemma}

Put $\eta=1/12$, $\tau=1/128$, and $\varepsilon_0=\eta\tau/2=1/3072$.

\subsection{One round of alphabet reduction}
The alphabet reduction must preserve the suffix decoding guarantee, not just the distance. We separate the received prefix into completed transmissions of large-alphabet symbols and a short tail whose corresponding transmissions are not yet complete. The block decoder controls the errors in the first part, while a local tree-code decoder recovers the tail.

Let $n\ge1$, $k=\lceil\log n\rceil$, and $B=(k+1)^2$, so that an input symbol of $C_{2^k}$ has $B$ bits. Let $D:\F_2^{4B}\to(\F_2^b)^{4B}$ be a causal linear code with a decoder of radius $\varepsilon_0$. We define a causal linear code $C':\F_2^n\to(\F_2^{48+2b})^n$.

Split the input into blocks $X_j=x_{(j-1)B+1:jB}$, regarded as input symbols of $C_{2^k}$; pad the final block with zeros when necessary. The $\lceil n/B\rceil\le2^k$ blocks occupy the first input positions of $C_{2^k}$. Only outputs for completed input blocks are transmitted. Let $Y_j\in\F_2^{3B}$ be the padded binary representation of the $j$-th output symbol of $C_{2^k}$ on $(X_1,X_2,\dots)$, which depends on $X_{1:j}$ only. The first component of the output at time $i$ is
\[
 A_i=\begin{cases}0,&i\le B,\\ E_B(Y_j)_r,&i=jB+r,\ j\ge1,\ 1\le r\le B.\end{cases}
\]
Thus $E_B(Y_j)$ is transmitted in the block immediately after block $j$. For $c\in\{0,1\}$ and $q\ge0$ let $W_{c,q}=[1+2B(2q+c),\,2B(2q+c)+4B]$ be the windows of the $c$-th local component. For fixed $c$ the windows are disjoint and, for $c=0$, they cover $\N$. If $i\in W_{c,q}$ with left end $v$, the $c$-th local output is $D(x_{v:i})_{i-v+1}$; it is $0$ if $i$ is in no window of component $c$. The output at time $i$ is $(A_i,\text{component }0,\text{component }1)$.

\begin{lemma}\label{lem:round}
The code $C'$ has a decoder of radius $\varepsilon_0$.
\end{lemma}
\begin{proof}
Let $r$ be a received prefix of length $t\le n$ satisfying \eqref{eq:suffix} with $\varepsilon_0$, and let $E$ be its set of corrupted positions. Put $p=\max(\lfloor t/B\rfloor-1,0)$. If $p\ge1$, then $(p+1)B\le t<(p+2)B$, and the words $E_B(Y_1),\dots,E_B(Y_p)$ have been received completely. Apply the block decoder to each received block, and interpret the recovered bits in the base alphabet by discarding padding. The resulting symbol $\widehat Y_j$ can differ from the true symbol only if $|E\cap[jB+1,(j+1)B]|>\tau B$. For $1\le q\le p$, let $f_q$ count the $j\in[p-q+1,p]$ for which $\widehat Y_j$ differs from the true base symbol. The blocks $[jB+1,(j+1)B]$ for $j\in[p-q+1,p]$ lie in the suffix $[(p-q+1)B+1,t]$, so by \eqref{eq:suffix},
\[
 f_q\,\tau B\le|E\cap[(p-q+1)B+1,\,t]|\le\varepsilon_0\bigl(t-(p-q+1)B\bigr)<\varepsilon_0(q+1)B\le2\varepsilon_0qB .
\]
Hence $f_q<(2\varepsilon_0/\tau)q=\eta q$ for all $q\in[p]$. Therefore the suffix condition of Theorem~\ref{thm:base} holds for the sequence $\widehat Y_1,\dots,\widehat Y_p$ with fraction $\eta=1/12$, and the decoder of Theorem~\ref{thm:base} returns $X_1,\dots,X_p=x_{1:pB}$.

It remains to find $x_{pB+1:t}$. Put $u=pB+1$, so $t-u+1<2B$. The left endpoints of the two window families together are $1,1+2B,1+4B,\dots$. Take $v=1+2B\lfloor(u-1)/2B\rfloor$, so $0\le u-v<2B$. Since $t-v+1=(t-u+1)+(u-v)<4B$, we have $[u,t]\subseteq[v,v+4B-1]$. The local outputs received on $[v,t]$ form a prefix of the code $D$ applied to $x_{v:t}$. For each $w\in[v,t]$, the number of corrupted local symbols in $[w,t]$ is at most $|E\cap[w,t]|\le\varepsilon_0(t-w+1)$. The decoder of $D$ returns $x_{v:t}$, and we keep $x_{u:t}$. Together with $x_{1:pB}$ this gives $x_{1:t}$.
\end{proof}

\subsection{Two rounds}
Let $n\ge1$, $k=\lceil\log n\rceil$, and define
\[
 B=(k+1)^2,\quad n_1=4B,\quad B_1=(1+\lceil\log n_1\rceil)^2,\quad n_2=4B_1 .
\]
Let $D_2$ be the code of Lemma~\ref{lem:small} with depth $n_2$; its radius is $1/8\ge\varepsilon_0$. Applying Lemma~\ref{lem:round} with $D=D_2$ at depth $n_1$ gives a code $D_1$ with output alphabet $\F_2^{64}$ and radius $\varepsilon_0$. Applying it again with $D=D_1$ at depth $n$ gives a code $C^{(n)}$ over $\F_2^{a_0}$ with
\[
 a_0=48+2(48+16)=176 .
\]

\begin{corollary}\label{cor:finite}
For every $n\ge1$ there is a causal $\F_2$-linear code $C^{(n)}:\F_2^n\to(\F_2^{a_0})^n$ with a decoder of radius $\varepsilon_0$ and, by Lemma~\ref{lem:dist}, tree-code distance at least $\varepsilon_0$. The code is constructed, and a prefix of length $t\le n$ is encoded and decoded, in $\softO(n)$ bit operations.
\end{corollary}
\begin{proof}
It remains to bound the running time. As $n\to\infty$, $B=O(\log^2 n)$ and $B_1=O((\log\log n)^2)$. The construction of the small code costs $2^{O(n_2)}=2^{O((\log\log n)^2)}=n^{o(1)}$. By Lemma~\ref{lem:block}, constructing $E_B,E_{B_1}$ costs $2^{O(\log^2(B+1))}+2^{O(\log^2(B_1+1))}=n^{o(1)}$. These codes are constructed once and reused in every window. The field $\F_{2^{k+1}}$ is constructed in $\softO(n)$ bit operations (Appendix~\ref{app:time}), and the field for depth $n_1$ in $\softO(B)$.

To encode, the base code on the $\lceil n/B\rceil$ blocks costs $\softO(n)$ by Theorem~\ref{thm:base}, plus the construction of the field; each field operation costs $\mathrm{poly}(k+1)$ bit operations. The block code $E_B$ is applied $\lceil n/B\rceil$ times at cost $\mathrm{poly}(B)$ each. There are at most $n/(2B)+2$ windows of $D_1$. After the shared construction of $D_2$, encoding one window costs $\softO(B)$ for its base code and block encodings, together with $O(n_1/B_1+1)$ local encodings of $D_2$ at $\mathrm{poly}(B_1)$ cost each. Thus the total for the local windows is $\softO(n+B)=\softO(n)$. In total this is $\softO(n)+n^{o(1)}$.

To decode a prefix, the base decoder and the $\lceil n/B\rceil$ block decoders cost $\softO(n)$. Then there is one call of the decoder of $D_1$ on a prefix of length at most $4B$, which in turn costs $\softO(B)$ plus one call of the decoder of $D_2$ at cost $2^{O(n_2)}=n^{o(1)}$. Altogether this is $\softO(n)+n^{o(1)}$.
\end{proof}

\subsection{Unbounded depth}\label{sec:infinite}
The finite-depth construction depends on its chosen depth. To obtain one code for all prefixes, we use the transmission schedule of \cite{BCY22}, sending symbols of the next finite-depth code before that code becomes the primary one. At time $1$, output $(C^{(1)}(x)_1,\,C^{(2)}(x)_1,\,0)$. For $k\ge1$ and $2^{k-1}<i\le2^k$, output
\begin{equation}\label{eq:infinite}
 \Bigl(C^{(2^k)}(x)_i,\ C^{(2^{k+1})}(x)_{2(i-2^{k-1})-1},\ C^{(2^{k+1})}(x)_{2(i-2^{k-1})}\Bigr).
\end{equation}
The indices in the second and third components are at most $2^k$ and at most $i$, so the code is causal. Call it $C$, with $\F_2^{3a_0}$ as output alphabet; it is linear.

For each $t\ge1$, put $k=\lceil\log t\rceil$. When $t\ge3$, the symbol $j\le t$ of $C^{(2^k)}$ was sent at the physical time
\[
 g(j)=\begin{cases}2^{k-2}+\lceil j/2\rceil,&j\le2^{k-1},\\ j,&j>2^{k-1}.\end{cases}
\]
This function is nondecreasing, $g(t)=t$, and every value is taken at most twice. Moreover, $g(j)-j=2^{k-2}-\lfloor j/2\rfloor\ge0$ for $j\le2^{k-1}$, so $g(j)\ge j$ for all $j$. For $t=1$ use the first component at time $1$. For $t=2$, the first virtual symbol of $C^{(2)}$ is the second component at time $1$, and the second virtual symbol is the first component at time $2$. In both cases $g(j)=j$. Suppose the received prefix satisfies \eqref{eq:suffix} with $\varepsilon=\varepsilon_0/2$, and let $E$ be its set of corrupted positions. Then for $u\le t$ the number of $j\in[u,t]$ with $g(j)\in E$ is at most
\[
 2|E\cap[g(u),t]|\le2\varepsilon(t-g(u)+1)\le\varepsilon_0(t-u+1).
\]
So the symbols $C^{(2^k)}(x)_{1:t}$ extracted from the physical prefix satisfy the hypothesis of the decoder of Corollary~\ref{cor:finite}, which returns $x_{1:t}$ in $\softO(t)$ time, since $2^k<2t$. By Lemma~\ref{lem:dist}, $C$ has tree-code distance at least $\varepsilon_0/2$.

To encode a prefix of length $t$ we need the codes $C^{(2^j)}$ for $0\le j\le k+1$, whose total depth is less than $2^{k+2}<8t$. By Corollary~\ref{cor:finite} this takes $\softO(t)$ bit operations, including the constructions. This proves Theorem~\ref{thm:main} with
\[
 a=3a_0=528,\qquad \varepsilon=\varepsilon_0/2=1/6144.
\]

\section*{Acknowledgments}
The author set the research objectives, directed the exploration of candidate constructions, and guided the transition from the search for explicit constructions to a decoding-based approach, selecting the technical directions pursued at each stage. OpenAI's GPT-6 and GPT-6.2 were used extensively to develop and analyze constructions and decoding algorithms, derive and check proofs, carry out computational checks, search the literature, and prepare the manuscript. The author is responsible for the mathematical claims and the final manuscript.

\appendix
\section{The block code}\label{app:block}
\begin{proof}[Proof of Lemma~\ref{lem:block}]
Let $r=\lceil\log_2(6B+2)\rceil$ and $m=\lceil3B/r\rceil$. Pad the input with zeros and identify it with $m$ elements of $\F_{2^r}$, the coefficients of a polynomial $P$ of degree less than $m$. Choose $2m$ distinct field elements $a_1,\ldots,a_{2m}$; indeed $2m\le6B+2\le 2^r$. The outer code sends $(P(a_i))_{i=1}^{2m}$, as in Reed--Solomon codes \cite{RS60}.

Put $e=\lfloor m/2\rfloor$. Given observations $w_i$, solve the homogeneous linear equations
\[
 A(a_i)=w_iL(a_i)\quad(1\le i\le2m),\qquad \deg A<m+e,\quad \deg L\le e.
\]
If the erroneous observation set is $T$ with $|T|\le e$, then
\[
 L(z)=\prod_{i\in T}(z-a_i),\qquad A(z)=P(z)L(z)
\]
is a solution. For any nonzero solution, $L\ne0$ because $A$ otherwise vanishes at $2m$ points and has degree less than $m+e\le2m$. Also,
\begin{align*}
 (A-PL)(a_i)&=0\quad(i\notin T),\\
 \deg(A-PL)&<m+e,\qquad 2m-|T|\ge m+e.
\end{align*}
Hence $A=PL$. The decoder chooses a nonzero solution by Gaussian elimination if one exists, and uses the quotient $A/L$ if it is a polynomial of degree less than $m$. In the remaining cases use the zero polynomial. Output the first $3B$ bits of the resulting coefficient vector, padded to $m$ coefficients. The procedure takes polynomial time and the argument above proves its correctness when $|T|\le e$.

For the inner code, take a binary linear map $G:\F_2^r\to\F_2^{4r}$ with minimum distance at least $r/2$. To see existence, draw its matrix uniformly. For fixed $u\ne0$, $Gu$ is uniform on $\F_2^{4r}$, and the entropy bound gives
\[
 \Pr\bigl(\mathrm{wt}(Gu)<r/2\bigr)\le 2^{-4r}\sum_{j\le r/2}\binom{4r}{j}\le 2^{-4r(1-H_2(1/8))}.
\]
Here $H_2(p)=-p\log_2p-(1-p)\log_2(1-p)$. Since $4(1-H_2(1/8))>1$, the union bound over the $2^r-1$ nonzero $u$ is less than one. Enumerating matrices in lexicographic order, stopping at the first valid matrix, and checking all images costs $2^{O(r^2)}$; nearest-neighbor inner decoding, with lexicographic tie-breaking, costs $2^r\operatorname{poly}(r)$.

The total bit length of the concatenation is
\[
 2m\cdot4r=8mr\le8(3B+r)\le48B,
\]
where $r\le3B$. Pad to $48B$ and group the bits into $B$ symbols. If at most $B/128$ such symbols are corrupted, the total bit error count is at most $48B/128=3B/8\le mr/8$. An incorrectly decoded inner word must have at least $r/4$ bit errors: otherwise its distance to the transmitted inner codeword is strictly smaller than its distance to any other codeword. Thus the number of erroneous outer symbols is at most
\[
 \left\lfloor\frac{mr/8}{r/4}\right\rfloor=\lfloor m/2\rfloor.
\]
The outer decoder recovers the message. The field can be constructed by the irreducibility tests of Appendix~\ref{app:time}. Encoding and decoding, including the inner nearest-neighbor searches, are polynomial in $B$ after the inner matrix has been fixed. The one-time inner search has complexity $2^{O(\log^2(B+1))}$.
\end{proof}

\section{Running time of the polynomial-valued code}\label{app:time}
Let $J$ be a set of columns with scalars $c_j\in\F$, and let $I$ be a set of rows. Then
\[
 \sum_{j\in J}\frac{c_j}{\alpha_i-\beta_j}=\frac{P(\alpha_i)}{Q(\alpha_i)},\qquad Q=\prod_{j\in J}(z-\beta_j),\quad P=\sum_{j\in J}c_j\prod_{j'\in J\setminus\{j\}}(z-\beta_{j'}).
\]
A balanced product tree builds $(P,Q)$ by the merging rule $(P_1,Q_1),(P_2,Q_2)\mapsto(P_1Q_2+P_2Q_1,\,Q_1Q_2)$. At each of the $O(\log(|J|+1))$ levels the degrees sum to $O(|J|)$. Evaluating $P$ and $Q$ at $\alpha_i$, $i\in I$, costs $\softO(|I|+|J|)$ by multipoint evaluation. So the \emph{Cauchy product} of $c$ on $J\times I$ costs $\softO(|I|+|J|)$ operations.

\paragraph{Encoding.} Every pair $j<i$ in $[t]$ lies in exactly one pair $(J,I)$ of the left and right halves of a dyadic interval of some level $h\ge1$, and $\ell(i,j)=h$ there. For such a pair,
\[
 \sum_{j\in J}\frac{Z^{k-h}x_j(Z)}{\alpha_i-\beta_j}=\sum_{\nu=0}^{k}Z^{k-h+\nu}\sum_{j\in J}\frac{[Z^\nu]x_j}{\alpha_i-\beta_j}\qquad(i\in I),
\]
which is $k+1$ Cauchy products. At a fixed level the pairs are disjoint, so after restriction to $[1,t]$ the row and column counts sum to at most $t$. Only levels $h\le\lceil\log t\rceil$ contribute. The diagonal terms $j=i$ are direct products. So encoding, and the computation of the residuals $\rho_i$ from the received symbols, cost $O(t(k+1))+\sum_{h\le\lceil\log t\rceil}\softO(t(k+1))=\softO(t(k+1))$ operations.

\paragraph{Decoding.} After a task $(\nu,l)$ the update of the residuals is
\[
 \rho_i\leftarrow\rho_i-\sum_{j\in J_l,\,j\le i}\frac{e_{j,\nu}Z^{\nu+k-\ell(i,j)}}{\alpha_i-\beta_j}\qquad(i\ge\min J_l).
\]
For $i>\max J_l$ the level $\ell(i,j)$ does not depend on $j\in J_l$, so a single Cauchy product gives the scalar sum for all such rows, and each row receives it at the coefficient index $\nu+k-\ell(\{i\},J_l)$. For $i\in J_l$ the same dyadic decomposition as for encoding applies, with scalar coefficients. In total an update costs $\softO(R_l)$. Lemma~\ref{lem:cauchy} with $g=|J_l|$ and $h=|J_{l+1}|$ costs $\softO(R_l)$ as well. There are $(k+1)$ tasks per interval, so by Lemma~\ref{lem:part} the total is
\[
 \sum_{l<m}(k+1)\,\softO(R_l)=\softO\Bigl((k+1)\sum_lR_l\Bigr)=\softO(t(k+1)).
\]
Sorting the $(k+1)(m-1)$ tasks is within this bound, since the priorities are integers of size $O(k\log t)$.

\paragraph{The field.} To construct $\F_{2^{k+1}}$ we enumerate the $2^{k+1}$ monic polynomials $f$ of degree $d=k+1$ over $\F_2$ in binary coefficient order and take the first irreducible polynomial. A polynomial $f$ is irreducible if and only if $Z^{2^d}\equiv Z\pmod f$ and $\gcd(f,Z^{2^{d/p}}-Z)=1$ for every prime $p\mid d$ \cite[Sec.~14.9]{GG13}. Each test takes $\mathrm{poly}(d)$ bit operations by repeated squaring. So the field is constructed in $2^{k+1}\mathrm{poly}(k+1)=\softO(N)$ bit operations, and the points $\alpha_i,\beta_j$ are taken in binary coordinate order. At depth $n$ this costs $\softO(n)$.

\section{The small code}\label{app:small}
\begin{proof}[Proof of Lemma~\ref{lem:small}]
Choose $g_0,\dots,g_{d-1}\in\F_2^8$ and put $C(x)_i=\sum_{j\le i}g_{i-j}x_j$. This map is causal and linear, and it commutes with shifts. So it suffices to show that for every $L\le d$ and every $x\in\F_2^L$ with $x_1=1$, at least $L/2$ of the outputs $C(x)_1,\dots,C(x)_L$ are nonzero; then any two inputs first differing at $u$ differ in at least $(t-u+1)/2$ outputs on $[u,t]$.

Fix such an $x$. Then $C(x)_i=g_{i-1}+\sum_{j=2}^ig_{i-j}x_j$ is $g_{i-1}$ plus a function of $g_0,\dots,g_{i-2}$. The map $(g_0,\dots,g_{L-1})\mapsto(C(x)_1,\dots,C(x)_L)$ is a bijection, so for uniformly random $g$ the outputs are independent and uniform on $\F_2^8$. If more than $L/2$ outputs are zero, some set of $\lceil L/2\rceil$ outputs is zero. This has probability at most
\[
 \binom L{\lceil L/2\rceil}2^{-8\lceil L/2\rceil}\le2^{L-4L}=2^{-3L}.
\]
There are $2^{L-1}$ choices of $x$, so the probability that some $L\le d$ fails is at most $\sum_{L\ge1}2^{L-1}2^{-3L}<1$. Hence a good tuple $(g_i)$ exists. Enumerating the $2^{8d}$ tuples in lexicographic order and taking the first that passes the checks on all inputs of all lengths $L\le d$ takes $2^{O(d)}$ time.

Decoding is by exhaustive search over the $2^t$ prefixes $x'$, selecting the lexicographically first one whose encoding has minimal Hamming distance to the received word $r$. Let $x$ be the true input and $x'\ne x$ a candidate, first differing from $x$ at $u$, and put $L=t-u+1$. The two encodings agree before $u$, and on $[u,t]$,
\[
 \dist(r_{u:t},C(x')_{u:t})\ge\dist(C(x)_{u:t},C(x')_{u:t})-\dist(r_{u:t},C(x)_{u:t})\ge\tfrac L2-\tfrac L8>\tfrac L8\ge\dist(r_{u:t},C(x)_{u:t}).
\]
So $x'$ has a strictly larger total distance, and the true input is returned. The search takes $2^{O(d)}$ time.
\end{proof}
\end{document}